\documentclass[a4paper,11pt]{article}
\pdfoutput=1
\usepackage{jheppub}
\usepackage{amsmath,amssymb}
\usepackage{float}
\usepackage{longtable}
\usepackage{multirow}
\usepackage[usenames,dvipsnames]{xcolor}
\usepackage{tabularx}
\newcolumntype{C}{>{\centering\arraybackslash}X}
\usepackage{tikz}
\newcommand{\ggHMasterDiagram}[1]{%
\begin{tikzpicture}[x=0.88pt,y=0.88pt,line width=0.75pt,
  every node/.style={font=\scriptsize,inner sep=0pt},
  ggh cut/.style={dash pattern=on 1.8pt off 1.8pt},
  ggh double/.style={double,double distance=1.05pt},baseline=(current bounding box.center)]
\path[use as bounding box] (-46,-33) rectangle (46,33);
\begin{pgfinterruptboundingbox}
\ifcase#1\relax
\or 
\draw[ggh cut] (0,18) -- (0,-18);
\draw (12,0) -- (24,6);
\node[anchor=south west] at (26,4) {$a$};
\draw (12,0) -- (24,-6);
\node[anchor=south west] at (26,-9) {$b$};
\draw[ggh double] (-12,0) arc[start angle=-180,end angle=-360,radius=12];
\draw (-12,0) arc[start angle=-180,end angle=0,radius=12];
\draw (-12,2.1437e-05) arc[start angle=143.13,end angle=36.87,radius=15];
\draw (-12,-2.1437e-05) arc[start angle=-143.13,end angle=-36.87,radius=15];
\draw (-24,6) -- (-12,0);
\node[anchor=south west] at (-29,4) {$a$};
\draw (-24,-6) -- (-12,0);
\node[anchor=south west] at (-29,-9) {$b$};
\or 
\draw (0,0) -- (-24,-18);
\draw[ggh cut] (-12,24) -- (-12,-24);
\draw (-24,18) -- (24,0);
\draw[ggh double] (24,0) -- (-24,-18);
\draw (0,0) -- (24,0);
\draw (0,0) -- (-24,18);
\draw (-24,18) -- (-24,-18);
\draw (-36,24) -- (-24,18);
\node[anchor=south west] at (-41,22) {$a$};
\draw (-36,-24) -- (-24,-18);
\node[anchor=south west] at (-41,-26) {$b$};
\draw (24,0) -- (36,6);
\node[anchor=south west] at (37,4) {$a$};
\draw (24,0) -- (36,-6);
\node[anchor=south west] at (37,-9) {$b$};
\or 
\draw (-24,18) -- (-24,-18);
\draw[ggh cut] (-12,24) -- (-12,-24);
\draw (0,0) -- (-24,18);
\draw (0,0) -- (24,0);
\draw (0,0) -- (-24,-18);
\draw (24,0) -- (36,-6);
\node[anchor=south west] at (38,-10) {$b$};
\draw (24,0) -- (36,6);
\node[anchor=south west] at (38,4) {$a$};
\draw (-36,-24) -- (-24,-18);
\node[anchor=south west] at (-41,-27) {$b$};
\draw (-36,24) -- (-24,18);
\node[anchor=south west] at (-41,22) {$a$};
\fill[white] (-6,5) ellipse[x radius=4,y radius=4,rotate=0];
\fill[white] (-6,-5) ellipse[x radius=4,y radius=3,rotate=0];
\draw (-23.9996,-0.000203966) arc[start angle=-118.072,end angle=-61.928,radius=51];
\draw[ggh double] (-23.9996,0.000203966) arc[start angle=118.072,end angle=61.928,radius=51];
\or 
\draw (12,-3) -- (-14,-3);
\draw[ggh double] (24,-18) -- (-24,-18);
\draw (24,18) -- (-14,-3);
\draw (24,18) -- (24,-18);
\draw (-36,18) -- (-24,18);
\node[anchor=south west] at (-41,15) {$a$};
\draw (24,-18) -- (36,-18);
\node[anchor=south west] at (38,-21) {$b$};
\draw (24,18) -- (36,18);
\node[anchor=south west] at (38,15) {$a$};
\fill[white] (-1,4) circle[radius=4.472];
\draw (12,-3) -- (-24,18);
\draw (-24,18) -- (-24,-18);
\draw (-36,-18) -- (-24,-18);
\node[anchor=south west] at (-41,-21) {$b$};
\draw (24,-18) -- (12,-3);
\draw (-14,-3) -- (-24,-18);
\draw[ggh cut] (-1,27) -- (-1,-27);
\or 
\draw (-24,18) -- (-24,-18);
\draw (0.928456,6.92845) arc[start angle=35.994,end angle=96.507,radius=27.103];
\draw (-23.9995,18.0006) arc[start angle=-144.006,end angle=-83.493,radius=27.103];
\draw (24,0) -- (0,7);
\draw (1,7) -- (-24,-19);
\fill[white] (-6,-1) ellipse[x radius=4,y radius=4,rotate=0];
\draw (24,0) -- (36,-6);
\node[anchor=south west] at (38,-10) {$b$};
\draw (24,0) -- (36,6);
\node[anchor=south west] at (38,3) {$a$};
\draw (-36,-24) -- (-24,-19);
\node[anchor=south west] at (-41,-28) {$b$};
\draw (-36,24) -- (-24,18);
\node[anchor=south west] at (-41,21) {$a$};
\draw[ggh cut] (-12,24) -- (-12,-24);
\draw[ggh double] (-24,0) -- (24,0);
\or 
\draw (-24,18) -- (-24,-18);
\draw (24,18) -- (-24,18);
\draw (24,-18) -- (-24,-18);
\draw[ggh cut] (-12,24) -- (-12,-24);
\draw (24,18) -- (24,-18);
\draw (12,-18) -- (-24,18);
\fill[white] (-7,2) ellipse[x radius=4,y radius=4,rotate=0];
\draw[ggh double] (24,18) -- (-24,-6);
\draw (24,-18) -- (36,-18);
\node[anchor=south west] at (38,-21) {$a$};
\draw (24,18) -- (36,18);
\node[anchor=south west] at (38,15) {$b$};
\draw (-36,18) -- (-24,18);
\node[anchor=south west] at (-41,15) {$a$};
\draw (-36,-18) -- (-24,-18);
\node[anchor=south west] at (-41,-21) {$b$};
\or 
\draw (24,-18) -- (-24,-18);
\draw[ggh cut] (-18,24) -- (18,-24);
\draw (0,-18) -- (0,-4);
\draw (0,5) -- (0,18);
\draw (-36,18) -- (-24,18);
\node[anchor=south west] at (-41,15) {$a$};
\draw (-36,-18) -- (-24,-18);
\node[anchor=south west] at (-41,-21) {$b$};
\draw (24,-18) -- (36,-18);
\node[anchor=south west] at (38,-21) {$b$};
\draw (24,18) -- (36,18);
\node[anchor=south west] at (38,15) {$a$};
\draw[ggh double] (24,18) -- (-24,-18);
\draw (24,18) -- (-24,18);
\draw (-24,18) -- (-24,-18);
\draw (24,18) -- (24,-18);
\or 
\draw (24,-18) -- (-24,-18);
\draw (24,18) -- (-24,18);
\draw[ggh double] (24,18) -- (-24,-18);
\draw[ggh cut] (18,24) -- (-18,-24);
\draw (-24,18) -- (-24,-18);
\draw (24,18) -- (24,-18);
\draw (0,-18) -- (0,-4);
\draw (0,5) -- (0,18);
\draw (24,-18) -- (36,-18);
\node[anchor=south west] at (39,-21) {$b$};
\draw (24,18) -- (36,18);
\node[anchor=south west] at (39,15) {$a$};
\draw (-36,18) -- (-24,18);
\node[anchor=south west] at (-41,15) {$a$};
\draw (-36,-18) -- (-24,-18);
\node[anchor=south west] at (-41,-21) {$b$};
\or 
\draw (-24,18) -- (-24,-18);
\draw (24,0) -- (-24,18);
\draw (2,8) -- (-24,-18);
\fill[white] (-9,-5) ellipse[x radius=4,y radius=4,rotate=0];
\draw (-2,4) -- (-24,12);
\draw[ggh cut] (-18,24) -- (-18,-24);
\draw (-36,24) -- (-24,18);
\node[anchor=south west] at (-41,21) {$a$};
\draw (-36,-24) -- (-24,-18);
\node[anchor=south west] at (-41,-28) {$b$};
\draw[ggh double] (-24,-6) -- (24,0);
\draw (24,0) -- (36,6);
\node[anchor=south west] at (39,3) {$a$};
\draw (24,0) -- (36,-6);
\node[anchor=south west] at (39,-10) {$b$};
\or 
\draw (24,-18) -- (-24,-18);
\draw (24,18) -- (-16,-18);
\draw[ggh double] (24,18) -- (-24,18);
\draw (24,18) -- (24,-18);
\draw[ggh cut] (-9,26) -- (-9,-28);
\draw (-36,18) -- (-24,18);
\node[anchor=south west] at (-42,15) {$a$};
\draw (24,-18) -- (36,-18);
\node[anchor=south west] at (39,-21) {$b$};
\draw (24,18) -- (36,18);
\node[anchor=south west] at (39,15) {$a$};
\fill[white] (-1,-4) circle[radius=4.472];
\draw (14,-18) -- (-25,18);
\draw (-24,18) -- (-24,-18);
\draw (-36,-18) -- (-24,-18);
\node[anchor=south west] at (-42,-21) {$b$};
\fi
\end{pgfinterruptboundingbox}
\end{tikzpicture}%
}

\input{mis-figs-ps5}
\definecolor{colA}{HTML}{c19277}
\definecolor{colB}{HTML}{e1bc91}
\definecolor{colD}{HTML}{62959c}
\hypersetup{
  citecolor=colA,     
  linkcolor=colA,     
  urlcolor=colD,      
}
\newcommand{\ep}{\ensuremath{\varepsilon}}

\newcommand{\dm}{\ensuremath{\mathrm{d}}}
\newcommand{\PN}[1]{\ensuremath{\mathcal{P}_{#1}}}
\title{Bootstrapping phase-space integrals via positivity constraints and dimensional recurrence relations}
\author{Andrey Pikelner}
\affiliation{Higgs Centre for Theoretical Physics, School of Physics and Astronomy,\\
  The University of Edinburgh, Edinburgh EH9 3FD, Scotland, UK}
\emailAdd{A.Pikelner@ed.ac.uk}
\abstract{
  We present a simple numerical method for the high-precision evaluation of
  phase-space master integrals. We use the positivity of a broad class of
  integrals at sufficiently large dimensions to obtain two-sided bounds on a
  common set of master integrals. We obtain these bounds by combining dimensional
  recurrence relations with a small set of integration-by-parts reductions of
  additional integrals. The block-triangular structure of the dimensional
  recurrence relations allows us to determine bounds for each block using the
  bounds already obtained for simpler integrals. For blocks containing a single
  master integral, the bounds are obtained directly, while coupled blocks require
  solving small linear programming problems. We illustrate the method with
  massless five-particle phase-space integrals and soft triple-real integrals for
  Higgs production in gluon fusion. The examples demonstrate both the precision
  the method can achieve and its limitations.
}
\notoc
\begin{document}
\maketitle
\clearpage
\flushbottom

\section{Introduction}
\label{sec:intro}
Precision measurements at the Large Hadron Collider test the Standard Model
and probe possible new physics. The increased sensitivity of the
High-Luminosity LHC and the precision goals of the proposed FCC-ee require
corresponding improvements in theoretical predictions~\cite{Azzi:2019hl,Freitas:2019fcc}.
Computing higher-order corrections in turn requires efficient methods for
evaluating the integrals that enter them.
Integration-by-parts (IBP) identities have become indispensable in higher-order
perturbative calculations. They apply to loop integrals~\cite{Chetyrkin:1981qh}
and, through reverse unitarity, to phase-space
integrals~\cite{Anastasiou:2002yz}. Their usual role is to reduce the complexity
of a calculation by expressing large families of integrals in terms of a small
set of master integrals~\cite{Laporta:2000dsw}.
IBP identities also play a central role in evaluating the master integrals. They
yield closed systems of differential equations in kinematic
variables~\cite{Kotikov:1990kg} and recurrence relations in the space-time
dimension~\cite{Tarasov:1996br,Lee:2009dh}. They also allow the master
integrals to be expressed in a quasi-finite basis better suited to direct
integration~\cite{vonManteuffel:2014qoa}.
In recent years, positivity has emerged as a valuable tool for the numerical
evaluation of Feynman integrals. When combined with integration-by-parts
identities, positivity can yield inequalities tight enough to determine master
integrals numerically.
In recent work~\cite{Zeng:2023jek}, Zeng obtained two-sided bounds on a broad
class of loop integrals with fixed external Euclidean kinematics by reducing
integrals with nonnegative integrands to a common master basis and solving the
resulting semidefinite programming problems. Although the method is general and
applies to any integral family with this property once IBP reduction is
available, improving the bounds in this approach typically requires additional
IBP reductions of increasing complexity.
A complementary class of methods combines positivity with differential equations
in the kinematic variables. At a given Euclidean kinematic point, the signs of
the derivatives implied by complete monotonicity give linear inequalities for
the values of the master integrals. In regions where these inequalities give
both upper and lower bounds, the values can be determined by solving a linear
programming problem~\cite{Henn:2024qwe,Ditsch:2025rdx}.
The Stieltjes property provides additional inequalities linking different orders
of the Taylor expansion. These inequalities can be used to formulate a
semidefinite program for bounding the master
integrals~\cite{Brochet:2026stieltjes}.
This study combines positivity constraints and integration-by-parts (IBP)
reductions with dimensional recurrence relations (DRR) to obtain high-precision
numerical results. In contrast to previous studies, we consider a narrower class
of integrals, specifically phase-space integrals of the type studied in
Refs.~\cite{Gehrmann-DeRidder:2003pne,Gituliar:2018bcr,Magerya:2019cvz}. The
method relies on the positivity of master integrals at shifted space-time
dimensions and of additional integrals that reduce to the same master-integral
basis. Expressing these integrals in terms of the master integrals at a common
reference dimension yields inequalities that are combined into two-sided bounds.
The bounds are determined in order of increasing integral complexity, utilising
the intervals already obtained for simpler integrals in the subsectors. This
procedure yields high-precision results for many nontrivial master integrals
with relatively few algebraic manipulations.
In Section~\ref{sec:method}, we present the method, illustrate it with a
four-particle phase-space master integral from
Ref.~\cite{Gehrmann-DeRidder:2003pne}, and describe the implementation. In
Section~\ref{sec:calc-ps5}, we apply the method to the massless five-particle
phase-space integrals calculated in Ref.~\cite{Gituliar:2018bcr}. In
Section~\ref{sec:ggh}, we extend the method to the soft triple-real integrals
for Higgs production in gluon fusion from Ref.~\cite{Anastasiou:2013soft} and
discuss the convergence and numerical precision of the method. We conclude in
Section~\ref{sec:conclusion}.

\section{Method}
\label{sec:method}
\subsection{Positivity of phase-space integrals}
\label{sec:pos-ps}
We start with the decay process $1\to N$ with massless particles in the final state,
following Ref.~\cite{Gituliar:2018bcr}. A time-like momentum $q$ decays into $N$
positive-energy on-shell momenta $p_i$. The momentum-space measure is
\begin{equation}
  \label{eq:ps-momentum-measure}
  \dm \mathrm{PS}_N =
  \left[\prod_{i=1}^{N}\dm^d p_i\,\delta^+(p_i^2)\right]
  \delta^{(d)}\!\left(q-\sum_{i=1}^{N}p_i\right),
  \qquad \delta^+(p^2)=\theta(p^0)\delta(p^2).
\end{equation}
The integrals considered here have the form
\begin{equation}
  \label{eq:ps-integral-definition}
  J_{\boldsymbol{a}}(d)=
  \int \dm\mathrm{PS}_N\, \frac{1}{D_1^{a_1}\dots D_m^{a_m}}.
\end{equation}
The denominators $D_i$ are sums of invariants
$s_{i_1\ldots i_r}=(p_{i_1}+\cdots+p_{i_r})^2$ and are nonnegative in the
physical region. In particular, $s_{ij}=2p_i\cdot p_j$ for $i\ne j$, $s_{ii}=0$,
and $\sum_{i<j}s_{ij}=q^2$. From now on without loss of generality we set
$q^2=1$. The overall dependence on $q^2$ can be restored by dimensional
analysis.
The phase-space measure~\eqref{eq:ps-momentum-measure} is nonnegative: the delta
functions restrict the integration to momenta satisfying the on-shell conditions
and momentum conservation without introducing minus signs.
The additional propagator denominators appearing
in~\eqref{eq:ps-integral-definition} are sums of nonnegative pair invariants, so
their inverse powers are also nonnegative. Together with the nonnegative
measure, this makes the integral positive whenever it converges and is nonzero.
Infinitely many integrals have this form. IBP identities express them through
a finite set of master integrals. Since the reduction coefficients can have
either sign, positivity of the additional integrals gives nontrivial
constraints on the masters.
Generating more constraints this way generally requires reducing more
complicated integrals. We therefore seek relations that can be reused to
generate further constraints without enlarging the IBP reduction.
Dimensional recurrence relations (DRR) provide such a construction.
For a fixed set of integrals convergent at sufficiently large $d$, DRR
express $\vec J(d+2n)$ through $\vec J(d)$, with $n=0,1,\ldots$.
Positivity at these different dimensions then supplies further constraints
on the same reference-dimension masters.
In applications, even convergent integrals are needed as series in the
dimensional-regularization parameter $\ep$, with $d=d_0-2\ep$ and $d_0$ an even
integer. The coefficients could be reconstructed from numerical values of
the integrals at dimensions close to $d_0$. For phase-space integrals, we
can go further: the next subsection establishes that a suitable normalization
makes the expansion coefficients themselves nonnegative. This allows us to
impose positivity constraints directly on the coefficients we seek.

\subsection{Positivity of \texorpdfstring{$\ep$}{ep}-expansion coefficients}
\label{sec:posit-expans-coeff}
We now turn from the values of the integrals to their expansion coefficients
at $d=d_0-2\ep$, with $d_0$ inside the convergence region. Positivity of an
integral alone does not determine the signs of these coefficients. To find
a normalization in which they are nonnegative, we use the invariant
representation of phase space, where the dependence on $d$ is explicit.
The $N$-particle phase-space integral with $m$ propagators can be written as an integral over invariants
\begin{equation}
  \label{eq:ps-invariant-integral}
  J_{\boldsymbol a}(d)=\mathcal A_N(d)
  \int\limits_0^\infty\left[\prod_{i<j}\dm s_{ij}\right]
  \delta\!\left(1-\sum_{i<j}s_{ij}\right)
  \Delta_N^{(d-N-1)/2}\theta(\Delta_N)
  \prod_{\alpha=1}^{m}D_\alpha(s)^{-a_\alpha},
\end{equation}
where the signed Gram determinant is built from the outgoing momenta
$p_1,\ldots,p_N$:
\begin{equation}
  \label{eq:ps-gram-determinant}
  \Delta_N=(-1)^{N+1}\det\!\left\{p_i\cdot p_j\right\}.
\end{equation}
The prefactor $\mathcal A_N(d)$ comes from the change of variables and
integration over the overall angular orientations. It depends only on $N$ and
$d$, not on the invariants or the additional propagators. Explicitly,
\begin{equation}
  \mathcal A_N(d)=2^{1-\frac{N(N+1)}{2}}
  \prod_{k=1}^{N-1}\frac{2\pi^{(d-k)/2}}{\Gamma((d-k)/2)}.
\end{equation}
The integration is restricted to the physical region by the Gram determinant
constraints, with the delta function imposing $\sum_{i<j}s_{ij}=1$.
All dependence on $d$ in representation~\eqref{eq:ps-invariant-integral} is
explicit: it enters only through the angular prefactor $\mathcal A_N(d)$ and the
power of $\Delta_N$. The integration region and the denominator factors are
independent of $d$.
In the convergence region, the Gram factor is nonnegative. Its expansion at
$d=d_0-2\ep$, however, introduces powers of $-\log\Delta_N$. These are
nonnegative when $0<\Delta_N\leq1$, whereas odd powers are negative when
$\Delta_N>1$. Thus positivity of the unexpanded factor alone does not settle the
signs of its expansion coefficients.
It is therefore useful to find a finite maximum $\Delta_N^*$ and rescale the
determinant as $\bar{\Delta}_N=\Delta_N/\Delta_N^*$. The normalized determinant
lies between zero and one, giving a factor with nonnegative expansion
coefficients once the overall prefactors are removed.
The allowed invariant region is a closed subset of the simplex defined by
$s_{ij}\geq0$ and $\sum_{i<j}s_{ij}=1$. The Gram determinant is continuous
and therefore attains a finite maximum on this compact region.
For massless decay phase space, this maximum can be calculated
explicitly~\cite{Gituliar:2018bcr}. It is attained at $s_{ij}=2/[N(N-1)]$ for
$i\ne j$. In the rest frame of the decaying particle, the final-state particles
have equal energies, and their spatial momenta point from the centre of a
regular $(N-1)$-simplex to its vertices. Substitution into the Gram determinant
gives
\begin{equation}
  \label{eq:decay-gram-maximum}
  \Delta_N^*=\frac{1}{N^N(N-1)^{N-1}},\qquad
  \bar{\Delta}_N=\frac{\Delta_N}{\Delta_N^*}\in[0,1].
\end{equation}
Knowing the maximum explicitly allows us to rescale the Gram determinant
to $[0,1]$ and identify an expansion kernel with coefficients of fixed sign.
Our first source of positivity constraints is provided by dimensional recurrence
relations, which connect master integrals in dimensions $d+2$ and
$d$~\cite{Tarasov:1996br,Lee:2009dh}. To avoid ambiguities associated with a
common $d$-dependent normalization, we write these relations for the ratios
$g_i(d)=J_i(d)/J_1(d)$. We usually choose the analytically known phase-space
volume as the first master integral, $J_1(d)=V_N(d)=\int \dm \mathrm{PS}_N$. In
this normalization, the DRR take the form
\begin{equation}
  \label{eq:ldrr-norm1}
  \vec g(d+2)=M(d)\vec g(d),\qquad
  \vec g(d)=\begin{pmatrix}1,&g_2(d),&\cdots&,g_n(d)\end{pmatrix}^{\!T}.
\end{equation}
The entries of $M(d)$ are rational functions of $d$. Since $g_1(d)\equiv1$, its
first row is $(1,0,\ldots,0)$.
Further constraints follow from the IBP reduction of additional positive
integrals $H_i(d)$ to the master basis,
\begin{equation}
  \label{eq:ibp-add-norm1}
  H_i(d)=\sum_j C_{ij}(d)J_j(d).
\end{equation}
These reductions hold for arbitrary $d$ and can therefore be combined with the
DRR to supply additional positivity constraints at each dimension where the
integrals converge.
The ratios $g_i(d)$ remove the common normalization, but their
$\ep$-expansion coefficients need not be nonnegative. To obtain integrals
with this property, we instead remove the angular prefactor and the power
of the Gram maximum from the invariant representation. Both the
phase-space volume $V_N(d)$ and the maximizing configuration and value
$\Delta_N^*$ are known analytically, so this normalization can be
constructed explicitly. For $J_1(d)=V_N(d)$, we introduce
\begin{equation}
  \label{eq:decay-prefactor}
  \PN{N}(d)=\frac{V_N(d)}{\mathcal A_N(d)}(\Delta_N^*)^{-(d-N-1)/2},
\end{equation}
and define the normalized integrals
\begin{equation}
  \label{eq:Xdef}
  X_i(d_0,\ep)=\frac{\PN{N}(d_0-2\ep)}{\PN{N}(d_0)}g_i(d_0-2\ep).
\end{equation}
The positive, $\ep$-independent denominator $\PN{N}(d_0)$ makes the
normalization factor equal to unity at $\ep=0$, so that $X_i(d_0,0)=g_i(d_0)$.
This avoids an overall rescaling of the leading coefficients and helps keep
their numerical size moderate, without affecting positivity. The first integral
is now the known function $X_1(d_0,\ep)=\PN{N}(d_0-2\ep)/\PN{N}(d_0)$ rather
than unity. We use this same normalization for the additional integrals reduced
by $C(d)$ in~\eqref{eq:ibp-add-norm1}. In this normalization, the invariant
representation becomes
\begin{equation}
  \label{eq:decay-positive-representation}
  X_i(d_0,\ep)=\frac{1}{\PN{N}(d_0)}
  \int\limits_0^\infty\left[\prod_{i<j}\dm s_{ij}\right]
  \delta\!\left(1-\sum_{i<j}s_{ij}\right)\theta(\Delta_N)
  w_i(s)\,\bar{\Delta}_N^{(d_0-N-1)/2}\bar{\Delta}_N^{-\ep}.
\end{equation}
The weight $w_i(s)$ contains the propagator and numerator factors and is
nonnegative in the physical region.
The only factor in Eq.~\eqref{eq:decay-positive-representation} that depends on
$\ep$ is
\begin{equation}
  \label{eq:positive-representation}
  \bar{\Delta}_N^{-\ep}
  =\sum_{k=0}^{\infty}\frac{[-\log\bar{\Delta}_N]^k}{k!}\ep^k.
\end{equation}
Since $0<\bar{\Delta}_N\leq1$, each term in this expansion has a nonnegative
coefficient. The remaining factors in the integrand are nonnegative as well. For
$d_0$ inside the convergence region, integration term by term therefore gives
\begin{equation}
  \label{eq:positive-coefficients}
  X_i(d_0,\ep)=\sum_{k=0}^{\infty}x_{i,k}(d_0)\ep^k,
  \qquad x_{i,k}(d_0)\geq0.
\end{equation}
We now illustrate how dimensional recurrence relations turn these
positivity properties into numerical bounds, using a simple
four-particle phase-space example.

\subsection{Positivity constraints in practice}
\label{sec:positivity-practice}
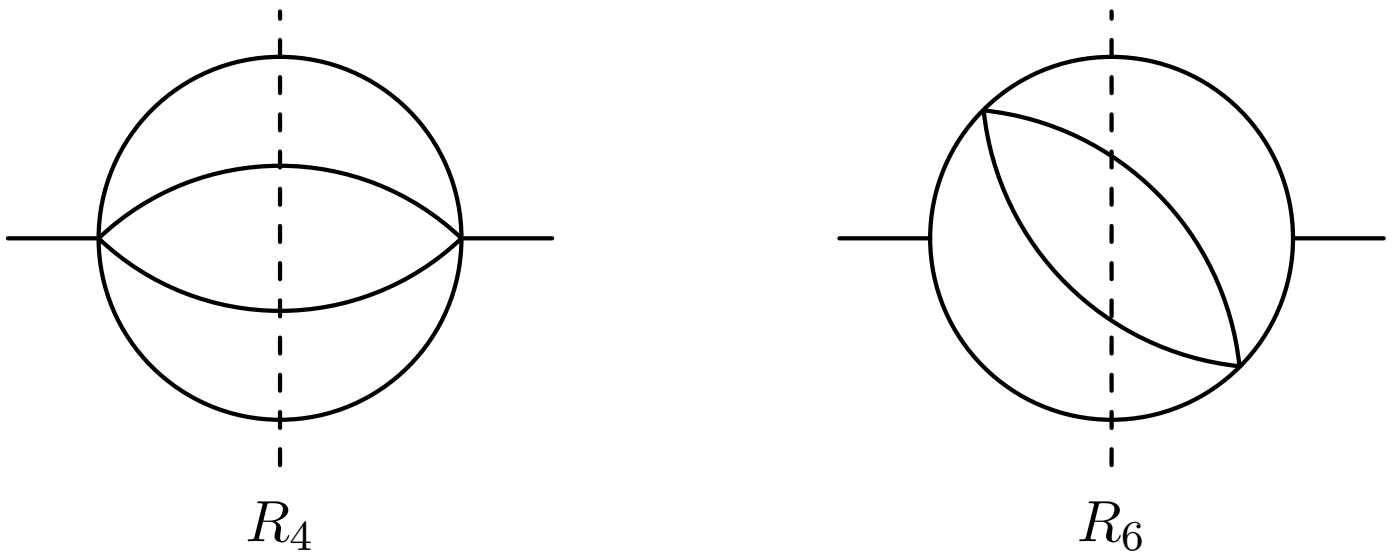
\begin{figure}[htbp]
  \centering
  \begin{tikzpicture}[line width=0.8pt,line cap=round]
    \begin{scope}
      \draw (0,0) circle[radius=1.2];
      \draw (-1.8,0)--(-1.2,0) (1.2,0)--(1.8,0);
      \draw (0,-1.26) ++(133.6028:1.74)
        arc[start angle=133.6028,end angle=46.3972,radius=1.74];
      \draw (0,1.26) ++(226.3972:1.74)
        arc[start angle=226.3972,end angle=313.6028,radius=1.74];
      \draw[dash pattern=on 3pt off 4pt] (0,-1.5)--(0,1.5);
      \node at (0,-1.9) {$R_4$};
    \end{scope}
    \begin{scope}[xshift=5.5cm]
      \draw (0,0) circle[radius=1.2];
      \draw (-1.8,0)--(-1.2,0) (1.2,0)--(1.8,0);
      \draw (-1.04287,-1.04287) ++(84.04998:1.89909)
        arc[start angle=84.04998,end angle=5.94998,radius=1.89909];
      \draw (1.04287,1.04287) ++(185.95:1.89909)
        arc[start angle=185.95,end angle=264.05,radius=1.89909];
      \draw[dash pattern=on 3pt off 4pt] (0,-1.5)--(0,1.5);
      \node at (0,-1.9) {$R_6$};
    \end{scope}
  \end{tikzpicture}
  \caption{Four-particle phase-space integrals $R_4$ and $R_6$ from Ref.~\cite{Gehrmann-DeRidder:2003pne}.
    The dashed vertical line denotes the four-particle cut.}
  \label{fig:ps4-masters}
\end{figure}

We illustrate the calculation from positivity constraints using the first
nontrivial four-particle phase-space example from
Ref.~\cite{Gehrmann-DeRidder:2003pne}. The two integrals are shown in
Fig.~\ref{fig:ps4-masters}. In the notation of that reference, they are
\begin{equation}
  \label{eq:ps4-master-definitions}
  R_4(d)=\int \dm\mathrm{PS}_4,
  \qquad
  R_6(d)=\int \dm\mathrm{PS}_4\,\frac{1}{s_{123}s_{234}},
\end{equation}
where we set $q^2=1$ so that the results at fixed $d_0$ depend only on $\ep$. We
use the analytically known phase-space volume $R_4$ to normalize the integrals
and define\footnote{We use $\nu=d/2$ to write the recurrence and its solution more compactly.}
\begin{equation}
  \vec g(\nu)=\begin{pmatrix}1, & g_6(\nu)\end{pmatrix}^T,
  \quad
  g_6(\nu)=\frac{R_6(2\nu)}{R_4(2\nu)}.
\end{equation}
Reducing the cut integrals with \texttt{LiteRed}~\cite{Lee:2012cn} gives
the matrix recurrence below. Since the first component of $\vec g(\nu)$
is unity, it reduces to a scalar recurrence for $g_6(\nu)$.
\begin{equation}
  \label{eq:ps4-drr}
  \vec g(\nu+1)=
  \begin{pmatrix} 1 & 0 \\ P(\nu) & Q(\nu)\end{pmatrix}\vec g(\nu),
  \quad \Rightarrow \quad
  g_6(\nu+1)=Q(\nu)g_6(\nu) + P(\nu),
\end{equation}
where
\begin{align}
  \label{eq:PQ-drr-ps4}
  P(\nu)&=\frac{(4\nu-1)(3\nu-1)
    \bigl(2340\nu^4-9396\nu^3+13697\nu^2-8568\nu+1944\bigr)}
    {3(2\nu-3)(\nu-1)^2(2\nu-1)(3\nu-4)(3\nu-2)},\\
  Q(\nu)&=-\frac{4(2\nu-3)(4\nu-3)(4\nu-1)(3\nu-1)}
    {(\nu-1)^2(2\nu-1)(3\nu-4)}.
\end{align}
The integral $R_6$ is finite near $d = 4$. More generally, the phase-space
integrals considered here are finite above a sufficiently large dimension. We
choose a reference dimension $d^*$ in this region and expand the normalized
integrals at $d^* = d^*_0 - 2\ep$,
\begin{equation}
  \label{eq:ref-dim-ep-exp}
  X_i(d_0^*,\ep) = x_{i,0}^* + x_{i,1}^* \ep + x_{i,2}^* \ep^2 + \mathcal{O}(\ep^3), \quad x^*_{i,k} \ge 0,
\end{equation}
The DRR then allows us to relate these results to $d=4-2\ep$. We choose the
reference dimension $d^*=6-2\ep$, corresponding to $\nu^*=3-\ep$. Iterating the
scalar recurrence in Eq.~\eqref{eq:ps4-drr} by $n\geq0$ steps gives
\begin{equation}
  \label{eq:ps4-g-solution}
  g_6(\nu^*+n)=H_n(\nu^*)\left[g_6(\nu^*)-B_n(\nu^*)\right],
\end{equation}
where
\begin{alignat}{3}
  &H_n(\nu^*) &&=\prod_{j=0}^{n-1}Q(\nu^*+j), && H_0=1, \\
  &B_n(\nu^*) && =-\sum_{k=0}^{n-1}
    \frac{P(\nu^* + k)}{H_{k+1}(\nu^*)},\quad     && B_0=0.
\end{alignat}
The factor $H_n$ propagates the initial value, while $B_n$ accounts for the
inhomogeneous term $P$. With $Q$ from Eq.~\eqref{eq:PQ-drr-ps4}, the product for
$H_n$ can be written as
\begin{equation}
  \label{eq:Hn-sol-ps4}
  H_n(\nu^*) =(-64)^n\frac{
    (\nu^*-\frac32)_n(\nu^*-\frac34)_n
    (\nu^*-\frac14)_n(\nu^*-\frac13)_n}
    {(\nu^*-1)_n^2(\nu^*-\frac12)_n(\nu^*-\frac43)_n},
\end{equation}
where $(a)_n=\Gamma(a+n)/\Gamma(a)$ is a Pochhammer symbol.
To impose positivity on the expansion coefficients, we express the
solution in terms of $X_6$ using Eq.~\eqref{eq:Xdef}. At $\nu^*=3-\ep$ this gives
\begin{equation}
  \label{eq:ps4-X-solution}
  X_6(6+2n,\ep)=
  \frac{\PN{4}(6+2(n-\ep))\PN{4}(6)
  }{\PN{4}(6+2n)\PN{4}(6-2\ep)}
  H_n(3-\ep)
  \left[X_6(6,\ep)-B_n(3-\ep)X_1(6,\ep)\right].
\end{equation}
The coefficients of the left-hand side are nonnegative by construction.
Expanding the right-hand side therefore gives inequalities for the coefficients
of $X_6(6,\ep)$. Here $\PN{4}$ is the normalization prefactor in
Eq.~\eqref{eq:decay-prefactor}.
At the reference dimension, we write the unknown integral $X_6$ and
the known first master integral $X_1$ as
\begin{equation}
  X_6(6,\ep)=x_0+x_1\ep+x_2\ep^2+\mathcal O(\ep^3),\qquad
  X_1(6,\ep)=1+c_1\ep+c_2\ep^2+\mathcal O(\ep^3).
\end{equation}
Here $x_k=x_{6,k}^*$, and $c_1$ and $c_2$ are the known expansion coefficients
of the analytic ratio $\PN{4}(6-2\ep)/\PN{4}(6)$. Expanding
Eq.~\eqref{eq:ps4-X-solution} for $n=1$ and $n=2$ and imposing nonnegativity at
each order gives the following inequalities
\begin{align}
 d=8-2\ep: &&x_0&\leq\frac{3929}{756},\nonumber\\
  &&x_1&\leq\frac{3929}{756}c_1-\frac{125105}{95256}
    +\frac{17}{42}x_0,\nonumber\\
  &&x_2&\leq\frac{3929}{756}c_2-\frac{125105}{95256}c_1
    -\frac{71242487}{150028200}
    +\frac{17}{42}x_1+\frac{1496}{11025}x_0,\\
  d=10-2\ep: &&x_0&\geq\frac{3338791}{648648},\nonumber\\
           && x_1&\geq\frac{3338791}{648648}c_1
    -\frac{63612378737}{29218349160}+\frac{97}{168}x_0,\nonumber\\
  && x_2&\geq\frac{3338791}{648648}c_2
    -\frac{63612378737}{29218349160}c_1
    -\frac{40046093999222783}{84232994426380800}\notag\\
  &&  &\hphantom{{}\geq{}}+\frac{97}{168}x_1+\frac{77863}{705600}x_0.
\end{align}
The sign of $H_n$ alternates, so consecutive dimension shifts give an upper and
a lower bound. Using only $d=50-2\ep$ and $d=52-2\ep$, we obtain the following
bounds on $x_0$, with endpoints rounded outwards.
\begin{align}
  x_0&\geq
  5.147861968038544494174322251120290649025630737,
  \nonumber\\
  x_0&\leq
  5.147861968038544494174322251120290649025694813.
  \label{eq:R6d6-x0-num}
\end{align}
The relative width of this interval is of order $10^{-41}$.
We then solve the constraints order by order at the same two dimensions. At
order $\ep$, we use the interval for $x_0$ in the inequalities for $x_1$. At
order $\ep^2$, we use the intervals for both $x_0$ and $x_1$ to bound $x_2$.
Rounding the endpoints outwards gives
\begin{align}
  x_1&\geq8.446163267260267265143939266954745775763677207,
    \nonumber\\
  x_1&\leq8.446163267260267265143939266954745775763744458,\label{eq:R6d6-x1-num}\\
  x_2&\geq9.703954782788917108990886486780659197731614815,
    \nonumber\\
  x_2&\leq9.703954782788917108990886486780659197731685804.\label{eq:R6d6-x2-num}
\end{align}
The relative interval widths for $x_1$ and $x_2$ are both of order
$10^{-42}$.
After shifting back to $d=4-2\ep$ and restoring the normalization of $R_6$, the
resulting intervals contain the analytic expansion coefficients from
Refs.~\cite{Gehrmann-DeRidder:2003pne,Gituliar:2018bcr}.
This example demonstrates how DRR turn positivity at different dimensions into
precise bounds on master integrals. For more complicated systems, we order the
masters according to their dependencies in the DRR and solve the resulting
blocks successively, order by order in $\ep$. Additional positive integrals may
be needed to obtain bounds from both sides. We can select reductions that
involve only the current block and previously bounded subsector masters, so that
each stage remains a small problem.
For a block containing a single master, the bounds follow directly from scalar
inequalities, as in the example above. For coupled blocks, standard linear
programming methods can solve the system of inequalities for the unknowns in the
current block at the current expansion order. The resulting intervals are then
used in subsequent stages.
When the positivity constraints are sufficiently restrictive, a modest number of
dimension shifts can provide the precision needed for phenomenological
applications. Higher precision can be sought by adding more dimension points
without performing new IBP reductions. This requires expanding the DRR matrices
to the desired order in $\ep$ and composing the shifts up to the largest
dimension used. The cost of these matrix operations can become a practical
limitation.

\subsection{Implementation}
\label{sec:implementation}
We provide a proof-of-concept C++ implementation of the method, available at
\begin{center}
  \url{https://github.com/apik/ps-pos-drr}.
\end{center}
For a system with $n$ master integrals and $m$ additional integrals, the program
reads three input files.
\begin{itemize}
  \item[\texttt{M}] - The $n\times n$ DRR matrix $M(d)$ in
    Eq.~\eqref{eq:ldrr-norm1}, with its full $d$ dependence.
  \item[\texttt{C}] - The $m\times n$ IBP reduction matrix $C(d)$ in
    Eq.~\eqref{eq:ibp-add-norm1}, with its full $d$ dependence.
  \item[\texttt{P}] - The analytic prefactor that determines $X_1$ through
    Eq.~\eqref{eq:Xdef}.
\end{itemize}
The command-line parameters specify the reference dimension, the first dimension
at which positivity is imposed, the number of dimension points, and the
expansion order in $\ep$.
We use \texttt{FLINT}~\cite{FLINT} to expand the matrices in $\ep$ and multiply
the resulting series using exact rational arithmetic. The known expansion
coefficients of $X_1$ generally contain transcendental constants. To obtain
numerical inequalities, we evaluate these coefficients with
\texttt{Arb}~\cite{Johansson:2017arb} at a precision sufficient to resolve the
narrow intervals sought for the unknown coefficients.
The $\ep$-expanded DRR system defines a dependency graph on the unknown
coefficients. Its strongly connected components form blocks, which are processed
successively in a topological ordering of the dependency graph between blocks.
Each positivity inequality, including those obtained from the additional
reductions in $C$, is assigned to the last block on which it depends. At that
stage, the contributions from earlier blocks are evaluated at the endpoints of
their intervals that give the least restrictive inequality for the current
block.
In the examples in Sections~\ref{sec:calc-ps5} and~\ref{sec:ggh}, each sector
contains a single master integral, so each block contains a single unknown
coefficient. Its interval is determined by the largest lower bound and the
smallest upper bound among the assigned inequalities. The resulting interval is
used in subsequent blocks. Additional dimension points supply further
inequalities to be treated by the same scalar comparisons.
For coupled blocks, the lower and upper bounds follow from minimizing and
maximizing each coefficient over the feasible region defined by the assigned
inequalities. The implementation uses \texttt{SoPlex}~\cite{SoPlex} to solve
these linear programs.
The positivity methods of Refs.~\cite{Zeng:2023jek,Ditsch:2025rdx} use
semidefinite programming and multivariable linear programming, respectively. In
the present method, the dependency structure of the DRR reduces the cost of
optimization by confining each problem to a single block. Even when several
coefficients are coupled, only the unknowns in the current block enter the
optimization, with previously computed bounds supplying intervals for
coefficients in earlier blocks.

\section{Five-particle phase space integrals from positivity constraints}
\label{sec:calc-ps5}
As a nontrivial example demonstrating the method, we calculate the massless
five-particle phase-space master integrals of
Refs.~\cite{Gituliar:2018bcr,Magerya:2019cvz}, defined by
Eq.~\eqref{eq:ps-integral-definition} with $N=5$ and $q^2=1$. The basis contains
31 master integrals with up to six additional propagators and only one master
integral per sector. The DRR matrix is therefore triangular, allowing successive
scalar bounds.
Using the definitions and ordering of Ref.~\cite{Gituliar:2018bcr}, we
report results for the ratios corresponding to our definition~\eqref{eq:ldrr-norm1}
\begin{equation}
  \label{eq:ps5-result-normalization}
  R_i^{(5)}(d) = \frac{F_i(d)}{F_1(d)},
  \qquad R_1^{(5)}(d)=1.
\end{equation}
Here $F_i$ are the published master integrals, with $F_1$ proportional to the
phase-space volume. We impose positivity on $X_i$ as defined in
Eq.~\eqref{eq:Xdef}, using the prefactor $\PN{5}$ obtained by setting $N=5$ in
Eq.~\eqref{eq:decay-prefactor}.
We supplement the DRR with 138 IBP reductions for integrals obtained by adding
dots to the uncut lines of the master integrals.
We run the program with
\begin{center}
  \texttt{./ps-pos-drr ps5 -r 6 -s 10 -n 300 -e 2 -p 1000}
\end{center}
The input matrices and prefactor are stored in the directory \texttt{ps5}. We
choose the reference dimension $d_0^\star=6$ and impose positivity at 300
dimension points, $d_0=10,12,\ldots,608$, through order $\ep^2$. Only the first
master integral is supplied analytically. Its transcendental expansion
coefficients are evaluated to 1000 decimal digits and enter the inequalities as
known numerical terms.
The run completes in several minutes on a standard laptop. We convert the bounds
on $X_i$ to bounds on $R_i^{(5)}(6-2\ep)=X_i(6,\ep)/X_1(6,\ep)$.
Table~\ref{tab:ps5-res} reports each expansion coefficient to 16 significant
digits and gives the order of magnitude of the interval width. With these
additional integrals, we obtain two-sided bounds for all coefficients.
\begingroup
 \renewcommand{\arraystretch}{1.3}
 \setlength{\tabcolsep}{4pt}
 \setlength{\LTcapwidth}{\textwidth}
 \begin{longtable}{c@{\hspace{0.6cm}}c@{\hspace{0.6cm}}c@{\hspace{0.6cm}}c@{\hspace{0.6cm}}l}
   \multicolumn{2}{c}{Integral} & Order & Numerical value & $\Delta$ \\ \hline\hline
   \endfirsthead
   \multicolumn{2}{c}{Integral} & Order & Numerical value & $\Delta$ \\ \hline\hline
   \endhead
   \endfoot
   \caption{The first three coefficients of the $\ep$ expansion of the normalized
   five-particle phase-space integrals $R_i^{(5)}(6-2\ep)$, rounded to 16 significant
   digits. The column $\Delta$ gives the order of magnitude of the interval
   width, which provides an estimate of the numerical error.}\label{tab:ps5-res}\\
   \endlastfoot
   \multirow{3}{*}{\psFiveMasterDiagram{2}} & \multirow{3}{*}{$R^{(5)}_{2}(6-2\ep)$} & $\ep^0$ & \texttt{171085.6210432917} & $10^{-432}$ \\*
                                & & $\ep^1$ & \texttt{415847.9292444694} & $10^{-431}$ \\*
                                & & $\ep^2$ & \texttt{881709.2756892018} & $10^{-430}$ \\
   \hline
   \multirow{3}{*}{\psFiveMasterDiagram{3}} & \multirow{3}{*}{$R^{(5)}_{3}(6-2\ep)$} & $\ep^0$ & \texttt{3.170448637828529} & $10^{-692}$ \\*
                                & & $\ep^1$ & \texttt{0.2386215007624976} & $10^{-691}$ \\*
                                & & $\ep^2$ & \texttt{0.1453365394227329} & $10^{-689}$ \\
   \hline
   \multirow{3}{*}{\psFiveMasterDiagram{4}} & \multirow{3}{*}{$R^{(5)}_{4}(6-2\ep)$} & $\ep^0$ & \texttt{1504.450694299877} & $10^{-547}$ \\*
                                & & $\ep^1$ & \texttt{1951.245260096058} & $10^{-546}$ \\*
                                & & $\ep^2$ & \texttt{2797.766621189429} & $10^{-545}$ \\
   \hline
   \multirow{3}{*}{\psFiveMasterDiagram{5}} & \multirow{3}{*}{$R^{(5)}_{5}(6-2\ep)$} & $\ep^0$ & \texttt{1007.523549168217} & $10^{-690}$ \\*
                                & & $\ep^1$ & \texttt{980.2747849764516} & $10^{-689}$ \\*
                                & & $\ep^2$ & \texttt{1236.056711068574} & $10^{-688}$ \\
   \hline
   \multirow{3}{*}{\psFiveMasterDiagram{6}} & \multirow{3}{*}{$R^{(5)}_{6}(6-2\ep)$} & $\ep^0$ & \texttt{619633.2474831098} & $10^{-587}$ \\*
                                & & $\ep^1$ & \texttt{1738636.327248981} & $10^{-586}$ \\*
                                & & $\ep^2$ & \texttt{4108640.821689850} & $10^{-585}$ \\
   \hline
   \multirow{3}{*}{\psFiveMasterDiagram{7}} & \multirow{3}{*}{$R^{(5)}_{7}(6-2\ep)$} & $\ep^0$ & \texttt{18.53230308493876} & $10^{-546}$ \\*
                                & & $\ep^1$ & \texttt{6.001148458781239} & $10^{-545}$ \\*
                                & & $\ep^2$ & \texttt{4.804631494382112} & $10^{-544}$ \\
   \hline
   \multirow{3}{*}{\psFiveMasterDiagram{8}} & \multirow{3}{*}{$R^{(5)}_{8}(6-2\ep)$} & $\ep^0$ & \texttt{20297.18947835416} & $10^{-434}$ \\*
                                & & $\ep^1$ & \texttt{50948.20999535899} & $10^{-432}$ \\*
                                & & $\ep^2$ & \texttt{110020.8398478738} & $10^{-431}$ \\
   \hline
   \multirow{3}{*}{\psFiveMasterDiagram{9}} & \multirow{3}{*}{$R^{(5)}_{9}(6-2\ep)$} & $\ep^0$ & \texttt{4312.882259237387} & $10^{-544}$ \\*
                                & & $\ep^1$ & \texttt{4479.507532101467} & $10^{-543}$ \\*
                                & & $\ep^2$ & \texttt{5871.650070342544} & $10^{-542}$ \\
   \hline
   \multirow{3}{*}{\psFiveMasterDiagram{10}} & \multirow{3}{*}{$R^{(5)}_{10}(6-2\ep)$} & $\ep^0$ & \texttt{7.150747729714214} & $10^{-692}$ \\*
                                & & $\ep^1$ & \texttt{1.073522070983444} & $10^{-691}$ \\*
                                & & $\ep^2$ & \texttt{0.7231841554468918} & $10^{-690}$ \\
   \hline
   \multirow{3}{*}{\psFiveMasterDiagram{11}} & \multirow{3}{*}{$R^{(5)}_{11}(6-2\ep)$} & $\ep^0$ & \texttt{62.66704646273691} & $10^{-544}$ \\*
                                & & $\ep^1$ & \texttt{28.12145636340192} & $10^{-543}$ \\*
                                & & $\ep^2$ & \texttt{24.38380775649799} & $10^{-542}$ \\
   \hline
   \multirow{3}{*}{\psFiveMasterDiagram{12}} & \multirow{3}{*}{$R^{(5)}_{12}(6-2\ep)$} & $\ep^0$ & \texttt{157.3352082899630} & $10^{-682}$ \\*
                                & & $\ep^1$ & \texttt{116.8281263526865} & $10^{-681}$ \\*
                                & & $\ep^2$ & \texttt{128.8326211282661} & $10^{-680}$ \\
   \hline
   \multirow{3}{*}{\psFiveMasterDiagram{13}} & \multirow{3}{*}{$R^{(5)}_{13}(6-2\ep)$} & $\ep^0$ & \texttt{13732.16554264157} & $10^{-681}$ \\*
                                & & $\ep^1$ & \texttt{31939.18843958784} & $10^{-680}$ \\*
                                & & $\ep^2$ & \texttt{66176.56759544225} & $10^{-679}$ \\
   \hline
   \multirow{3}{*}{\psFiveMasterDiagram{14}} & \multirow{3}{*}{$R^{(5)}_{14}(6-2\ep)$} & $\ep^0$ & \texttt{268.4596892869545} & $10^{-443}$ \\*
                                & & $\ep^1$ & \texttt{203.8174368585167} & $10^{-442}$ \\*
                                & & $\ep^2$ & \texttt{226.3428074254930} & $10^{-441}$ \\
   \hline
   \multirow{3}{*}{\psFiveMasterDiagram{15}} & \multirow{3}{*}{$R^{(5)}_{15}(6-2\ep)$} & $\ep^0$ & \texttt{63316.35589598959} & $10^{-432}$ \\*
                                & & $\ep^1$ & \texttt{162053.0986872782} & $10^{-431}$ \\*
                                & & $\ep^2$ & \texttt{350774.0291087492} & $10^{-430}$ \\
   \hline
   \multirow{3}{*}{\psFiveMasterDiagram{16}} & \multirow{3}{*}{$R^{(5)}_{16}(6-2\ep)$} & $\ep^0$ & \texttt{44117.89787484970} & $10^{-347}$ \\*
                                & & $\ep^1$ & \texttt{102374.5674711168} & $10^{-345}$ \\*
                                & & $\ep^2$ & \texttt{212267.1619633596} & $10^{-344}$ \\
   \hline
   \multirow{3}{*}{\psFiveMasterDiagram{17}} & \multirow{3}{*}{$R^{(5)}_{17}(6-2\ep)$} & $\ep^0$ & \texttt{1243.136870124980} & $10^{-794}$ \\*
                                & & $\ep^1$ & \texttt{1228.412291829138} & $10^{-793}$ \\*
                                & & $\ep^2$ & \texttt{1553.662973568450} & $10^{-792}$ \\
   \hline
   \multirow{3}{*}{\psFiveMasterDiagram{18}} & \multirow{3}{*}{$R^{(5)}_{18}(6-2\ep)$} & $\ep^0$ & \texttt{300402.9860908020} & $10^{-441}$ \\*
                                & & $\ep^1$ & \texttt{945659.5282918020} & $10^{-440}$ \\*
                                & & $\ep^2$ & \texttt{2397769.571296486} & $10^{-439}$ \\
   \hline
   \multirow{3}{*}{\psFiveMasterDiagram{19}} & \multirow{3}{*}{$R^{(5)}_{19}(6-2\ep)$} & $\ep^0$ & \texttt{498329.7866885634} & $10^{-432}$ \\*
                                & & $\ep^1$ & \texttt{1488684.298981162} & $10^{-431}$ \\*
                                & & $\ep^2$ & \texttt{3655925.409847964} & $10^{-430}$ \\
   \hline
   \multirow{3}{*}{\psFiveMasterDiagram{20}} & \multirow{3}{*}{$R^{(5)}_{20}(6-2\ep)$} & $\ep^0$ & \texttt{2362594.857762264} & $10^{-431}$ \\*
                                & & $\ep^1$ & \texttt{6383682.251683594} & $10^{-429}$ \\*
                                & & $\ep^2$ & \texttt{14697137.44515000} & $10^{-428}$ \\
   \hline
   \multirow{3}{*}{\psFiveMasterDiagram{21}} & \multirow{3}{*}{$R^{(5)}_{21}(6-2\ep)$} & $\ep^0$ & \texttt{63147.87634937589} & $10^{-681}$ \\*
                                & & $\ep^1$ & \texttt{134338.6286943019} & $10^{-680}$ \\*
                                & & $\ep^2$ & \texttt{267530.2216494305} & $10^{-678}$ \\
   \hline
   \multirow{3}{*}{\psFiveMasterDiagram{22}} & \multirow{3}{*}{$R^{(5)}_{22}(6-2\ep)$} & $\ep^0$ & \texttt{840453.9429209914} & $10^{-551}$ \\*
                                & & $\ep^1$ & \texttt{1948723.780012284} & $10^{-550}$ \\*
                                & & $\ep^2$ & \texttt{4007268.672947950} & $10^{-549}$ \\
   \hline
   \multirow{3}{*}{\psFiveMasterDiagram{23}} & \multirow{3}{*}{$R^{(5)}_{23}(6-2\ep)$} & $\ep^0$ & \texttt{1443198.318748400} & $10^{-542}$ \\*
                                & & $\ep^1$ & \texttt{3094598.628272112} & $10^{-541}$ \\*
                                & & $\ep^2$ & \texttt{6048084.887443732} & $10^{-539}$ \\
   \hline
   \multirow{3}{*}{\psFiveMasterDiagram{24}} & \multirow{3}{*}{$R^{(5)}_{24}(6-2\ep)$} & $\ep^0$ & \texttt{139263.9235122182} & $10^{-346}$ \\*
                                & & $\ep^1$ & \texttt{328650.3026169200} & $10^{-345}$ \\*
                                & & $\ep^2$ & \texttt{687029.3970747895} & $10^{-344}$ \\
   \hline
   \multirow{3}{*}{\psFiveMasterDiagram{25}} & \multirow{3}{*}{$R^{(5)}_{25}(6-2\ep)$} & $\ep^0$ & \texttt{335128.1021857823} & $10^{-542}$ \\*
                                & & $\ep^1$ & \texttt{894512.8493888000} & $10^{-541}$ \\*
                                & & $\ep^2$ & \texttt{2068435.618181260} & $10^{-540}$ \\
   \hline
   \multirow{3}{*}{\psFiveMasterDiagram{26}} & \multirow{3}{*}{$R^{(5)}_{26}(6-2\ep)$} & $\ep^0$ & \texttt{15.37640411325168} & $10^{-545}$ \\*
                                & & $\ep^1$ & \texttt{3.027404666093377} & $10^{-544}$ \\*
                                & & $\ep^2$ & \texttt{2.141406922708541} & $10^{-543}$ \\
   \hline
   \multirow{3}{*}{\psFiveMasterDiagram{27}} & \multirow{3}{*}{$R^{(5)}_{27}(6-2\ep)$} & $\ep^0$ & \texttt{697.1894783541633} & $10^{-544}$ \\*
                                & & $\ep^1$ & \texttt{685.8811159935899} & $10^{-542}$ \\*
                                & & $\ep^2$ & \texttt{860.4276575631339} & $10^{-541}$ \\
   \hline
   \multirow{3}{*}{\psFiveMasterDiagram{28}} & \multirow{3}{*}{$R^{(5)}_{28}(6-2\ep)$} & $\ep^0$ & \texttt{52.85383653942342} & $10^{-544}$ \\*
                                & & $\ep^1$ & \texttt{18.06945326309057} & $10^{-543}$ \\*
                                & & $\ep^2$ & \texttt{14.74461496529877} & $10^{-541}$ \\
   \hline
   \multirow{3}{*}{\psFiveMasterDiagram{29}} & \multirow{3}{*}{$R^{(5)}_{29}(6-2\ep)$} & $\ep^0$ & \texttt{44117.89787484970} & $10^{-273}$ \\*
                                & & $\ep^1$ & \texttt{92645.44811582386} & $10^{-272}$ \\*
                                & & $\ep^2$ & \texttt{171559.0797565244} & $10^{-271}$ \\
   \hline
   \multirow{3}{*}{\psFiveMasterDiagram{30}} & \multirow{3}{*}{$R^{(5)}_{30}(6-2\ep)$} & $\ep^0$ & \texttt{63316.35589598959} & $10^{-273}$ \\*
                                & & $\ep^1$ & \texttt{160856.1099186112} & $10^{-272}$ \\*
                                & & $\ep^2$ & \texttt{346502.0315608196} & $10^{-271}$ \\
   \hline
   \multirow{3}{*}{\psFiveMasterDiagram{31}} & \multirow{3}{*}{$R^{(5)}_{31}(6-2\ep)$} & $\ep^0$ & \texttt{89611.06172143346} & $10^{-463}$ \\*
                                & & $\ep^1$ & \texttt{264517.0763429664} & $10^{-462}$ \\*
                                & & $\ep^2$ & \texttt{638317.9753940759} & $10^{-461}$ \\
   \hline
 \end{longtable}
 \endgroup

For this family, the method determines the expansion coefficients to
hundreds of significant digits in several minutes, well beyond the
precision needed for phenomenological applications. For numerical checks
of the analytic results of Ref.~\cite{Gituliar:2018bcr}, the present method
is substantially faster and more precise than the direct integration used
for those checks in that work.

\section{Soft real-emission integrals for Higgs production in gluon fusion}
\label{sec:ggh}
The method used above for massless five-particle phase-space integrals extends
to a broader class of real-emission integrals. The integrals must converge at
sufficiently large $d$ and admit a representation from which the signs of their
$\ep$-expansion coefficients can be established. We illustrate this extension
with the triple-real integrals in the soft limit of Higgs production in gluon
fusion near
threshold~\cite{Anastasiou:2013soft,Zhu:2014fma,Li:2014afw,Duhr:2022cob}.
These integrals enter the triple-real contribution to the
N$^3$LO corrections for the process
\begin{equation}
  g(p_a)+g(p_b) \longrightarrow H(q)+j(k_1)+j(k_2)+j(k_3),
\end{equation}
where $k_1,k_2,k_3$ denote the momenta of the emitted massless partons $j$. In
the leading soft limit, all three emitted momenta become small compared with the
Higgs mass, and the partonic centre-of-mass energy approaches threshold,
$(p_a+p_b)^2\to m_H^2$. The calculation in this limit requires ten master
integrals, which were identified and evaluated in
Ref.~\cite{Anastasiou:2013soft}. We adopt the soft phase-space measure and
volume normalization of that reference.
After rescaling the emitted momenta and extracting the overall threshold power,
we integrate over the rescaled momenta $k_1,k_2,k_3$ at fixed incoming momenta
$p_a,p_b$. With $P=p_a+p_b$ and in units where $P^2=1$, the soft phase-space
measure is
\begin{equation}
  \label{eq:ggh-soft-measure}
  \dm\Phi_4^S=(2\pi)^{4-3d}
  \left[\prod_{i=1}^3\dm^dk_i\,\delta^+(k_i^2)\right]
  \delta\!\left(1-2P\cdot\sum_{i=1}^3k_i\right).
\end{equation}
The first master is the analytically known soft phase-space volume,
\begin{equation}
  \label{eq:ps-ggH}
  \Phi_4^S(d)=\int \dm\Phi_4^S
  =\frac{\Gamma(d/2-1)^3}{2(4\pi)^{3d/2-1}\Gamma(3d-6)}.
\end{equation}
The master integrals $\mathcal F_i$ of Ref.~\cite{Anastasiou:2013soft} are
already normalized by this volume. In the conventions of that reference, all
linear denominators are negative in the physical region. Making them positive
reverses the sign of each integral with an odd number of linear denominators.
Thus $g_i=-\mathcal F_i$ for $i=2,6,9$ and $g_i=\mathcal F_i$ otherwise, with
$g_1=1$. The results table displays these signs explicitly.
To make the dependence on $d$ explicit, we use an invariant representation that
includes scalar products with the incoming momenta. With
$s_{ab}=2p_a\cdot p_b=1$, the nonnegative invariants are
\begin{align}
  & s_{ai}=2p_a\cdot k_i, && s_{bi}=2p_b\cdot k_i,&&
  s_{ij}=2k_i\cdot k_j, &&  i,j=1,2,3.
\end{align}
In terms of these invariants,
\begin{equation}
  \label{eq:ggh-soft-invariant-integral}
  g_i(d)=\frac{\mathcal A_S(d)}{\Phi_4^S(d)}
  \int\limits_0^\infty\prod_{j=1}^3 \dm s_{aj}\,\dm s_{bj}
  \prod_{j<k} \dm s_{jk}
  \delta\!\left(1-\sum_{j=1}^3(s_{aj}+s_{bj})\right)
  \Delta_S^{(d-6)/2}\Theta(\Delta_S)w_i(s),
\end{equation}
The weight $w_i(s)$ contains the denominator and numerator factors and is
nonnegative in the physical region. The integration is also subject to the
remaining Gram constraints that select this region. The dependence on $d$ enters
through the ratio $\mathcal A_S(d)/\Phi_4^S(d)$ and the power of the Gram
determinant
\begin{equation}
  \label{eq:ggh-soft-gram}
  \Delta_S=\det\{v_\alpha\cdot v_\beta\},\qquad
  v=(p_a,p_b,k_1,k_2,k_3).
\end{equation}
The change of variables and the integration over the transverse angular
orientations give the prefactor
\begin{equation}
  \mathcal A_S(d)=
  \frac{2^{-d-13}\pi^{-3d/2-1}}
       {\Gamma(d/2-1)\Gamma(d-4)}.
\end{equation}
For soft integrals in the form of Eq.~\eqref{eq:ggh-soft-invariant-integral},
the Gram determinant maximum needed for normalization can also be found
explicitly. As in the decay example, the emissions at the maximum have equal
energies in the centre-of-mass frame, and the tips of their spatial momenta form
a regular $(N-1)$-simplex. The momenta point along mutually perpendicular
directions transverse to the beam axis. For $N$ soft emissions, the maximum of
the signed Gram determinant $(-1)^{N+1}\det\{v_\alpha\cdot v_\beta\}$ is
\begin{equation}
  \Delta_{S,N}^*=\frac{1}{4(2N)^{2N}}.
\end{equation}
For the three soft emissions considered here, $\Delta_S^*=1/186624$. As in the
five-particle example of Section~\ref{sec:calc-ps5}, we divide the Gram
determinant by its maximum and remove the angular factor to obtain integrals
with nonnegative $\ep$-expansion coefficients. We write
\begin{equation}
  X_i(d_0,\ep)=\frac{\PN{S}(d_0-2\ep)}{\PN{S}(d_0)}g_i(d_0-2\ep).
\end{equation}
Following Eq.~\eqref{eq:decay-prefactor}, the prefactor is
\begin{equation}
  \label{eq:ggh-soft-prefactor}
  \PN{S}(d)=\frac{\Phi_4^S(d)}{\mathcal A_S(d)}
  (\Delta_S^*)^{-(d-6)/2}
  =\pi^2\,2^{d/2-1}5832^{d/2-3}
  \frac{\Gamma(d/2-1)^4\Gamma(d-4)}{\Gamma(3d-6)}.
\end{equation}
Since $g_1\equiv1$, the first integral is known analytically as
$X_1(d_0,\ep)=\PN{S}(d_0-2\ep)/\PN{S}(d_0)$. We supply its expansion
coefficients as input and determine those of the remaining $X_i$ from positivity
constraints and the DRR.
For the numerical calculation, we supply 15 additional IBP reductions for
integrals with dots on uncut lines, including one integral with a simple
numerator. With the input files stored in the \texttt{ggH} directory, we run
\begin{center}
  \texttt{./ps-pos-drr ggH -r 6 -s 12 -n 300 -e 2 -p 1000}
\end{center}
The reference dimension is $d_0^\star=6$. Positivity is imposed through order
$\ep^2$ at 300 even dimension points from $d_0=12$ to $d_0=610$. The known
coefficients of $X_1$ are evaluated to 1000 decimal digits for use in the
inequalities.
Table~\ref{tab:ggH-res} reports the $\ep$-expansion coefficients of the
volume-normalized integrals $g_i(6-2\ep)=X_i(6,\ep)/X_1(6,\ep)$. In terms of the
integrals $\mathcal F_i$ of Ref.~\cite{Anastasiou:2013soft}, the
positive-denominator convention gives $g_i=-\mathcal F_i$ for $i=2,6,9$ and
$g_i=\mathcal F_i$ otherwise.
\begingroup
\renewcommand{\arraystretch}{1.3}
\setlength{\tabcolsep}{4pt}
\setlength{\LTcapwidth}{\textwidth}
\begin{longtable}{c@{\hspace{0.6cm}}c@{\hspace{0.6cm}}c@{\hspace{0.6cm}}c@{\hspace{0.6cm}}l}
  \multicolumn{2}{c}{Integral} & Order & Numerical value & $\Delta$ \\ \hline\hline
  \endfirsthead
  \multicolumn{2}{c}{Integral} & Order & Numerical value & $\Delta$ \\ \hline\hline
  \endhead
  \endfoot
  \caption{The first three $\ep$-expansion coefficients of the soft
    real-emission integrals with positive denominators at $d=6-2\ep$.
    Values are rounded to 16 significant digits. Column $\Delta$ shows
    the order of magnitude of the interval width.}\label{tab:ggH-res}\\
  \endlastfoot
  \multirow{3}{*}{\ggHMasterDiagram{2}} & \multirow{3}{*}{$-\mathcal{F}_{2}(6-2\ep)$} & $\ep^0$ & \texttt{129.0916429215350} & $10^{-439}$ \\*
                               & & $\ep^1$ & \texttt{80.90679779607652} & $10^{-437}$ \\*
                               & & $\ep^2$ & \texttt{85.31921673560381} & $10^{-436}$ \\
  \hline
  \multirow{3}{*}{\ggHMasterDiagram{3}} & \multirow{3}{*}{$\mathcal{F}_{3}(6-2\ep)$} & $\ep^0$ & \texttt{5107.877809437953} & $10^{-187}$ \\*
                               & & $\ep^1$ & \texttt{7942.329090073676} & $10^{-186}$ \\*
                               & & $\ep^2$ & \texttt{12382.05868956560} & $10^{-185}$ \\
  \hline
  \multirow{3}{*}{\ggHMasterDiagram{4}} & \multirow{3}{*}{$\mathcal{F}_{4}(6-2\ep)$} & $\ep^0$ & \texttt{134424.4165340149} & $10^{-436}$ \\*
                               & & $\ep^1$ & \texttt{283767.4294385511} & $10^{-435}$ \\*
                               & & $\ep^2$ & \texttt{559658.3129226181} & $10^{-434}$ \\
  \hline
  \multirow{3}{*}{\ggHMasterDiagram{5}} & \multirow{3}{*}{$\mathcal{F}_{5}(6-2\ep)$} & $\ep^0$ & \texttt{267.8778094379534} & $10^{-257}$ \\*
                               & & $\ep^1$ & \texttt{170.6362679473420} & $10^{-256}$ \\*
                               & & $\ep^2$ & \texttt{178.0929635235149} & $10^{-255}$ \\
  \hline
  \multirow{3}{*}{\ggHMasterDiagram{6}} & \multirow{3}{*}{$-\mathcal{F}_{6}(6-2\ep)$} & $\ep^0$ & \texttt{6333.780090204467} & $10^{-437}$ \\*
                               & & $\ep^1$ & \texttt{9337.469135541969} & $10^{-436}$ \\*
                               & & $\ep^2$ & \texttt{14525.74002899729} & $10^{-435}$ \\
  \hline
  \multirow{3}{*}{\ggHMasterDiagram{7}} & \multirow{3}{*}{$\mathcal{F}_{7}(6-2\ep)$} & $\ep^0$ & \texttt{118109.1321900000} & $10^{-4}$ \\*
                               & & $\ep^1$ & \texttt{212487.8350194555} & $10^{-3}$ \\*
                               & & $\ep^2$ & \texttt{358869.1304832876} & $10^{-2}$ \\
  \hline
  \multirow{3}{*}{\ggHMasterDiagram{8}} & \multirow{3}{*}{$\mathcal{F}_{8}(6-2\ep)$} & $\ep^0$ & \texttt{21687.39601081700} & $10^{-7}$ \\*
                               & & $\ep^1$ & \texttt{35642.14420817664} & $10^{-6}$ \\*
                               & & $\ep^2$ & \texttt{58930.46726642138} & $10^{-5}$ \\
  \hline
  \multirow{3}{*}{\ggHMasterDiagram{9}} & \multirow{3}{*}{$-\mathcal{F}_{9}(6-2\ep)$} & $\ep^0$ & \texttt{146047.6386289032} & $10^{-255}$ \\*
                               & & $\ep^1$ & \texttt{300775.6280707870} & $10^{-254}$ \\*
                               & & $\ep^2$ & \texttt{570760.8063179709} & $10^{-253}$ \\
  \hline
  \multirow{3}{*}{\ggHMasterDiagram{10}} & \multirow{3}{*}{$\mathcal{F}_{10}(6-2\ep)$} & $\ep^0$ & \texttt{29209.52772578064} & $10^{-436}$ \\*
                               & & $\ep^1$ & \texttt{59581.29528194369} & $10^{-435}$ \\*
                               & & $\ep^2$ & \texttt{116387.7971695092} & $10^{-434}$ \\
  \hline
\end{longtable}
\endgroup

Despite the high precision achieved for most integrals in
Table~\ref{tab:ggH-res}, the intervals for $\mathcal F_7$ and $\mathcal F_8$
remain substantially wider. This difference motivates a closer look at
how the dimensional recurrences control the convergence of the bounds.

\subsection{Analysis of slow convergence}
\label{sec:analys-convergence}
\begin{figure}[!t]
  \centering
  \begin{tikzpicture}[x=1.3pt,y=1.3pt,line width=0.75pt,
    every node/.style={font=\scriptsize,inner sep=0pt},
    ggh cut/.style={dash pattern=on 1.8pt off 1.8pt},
    ggh double/.style={double,double distance=1.05pt}]
    \draw (-24,18) -- (24,18);
    \draw (-24,-18) -- (24,-18);
    \draw (-24,18) -- (-24,-18);
    \draw (24,18) -- (24,-18);
    \draw (0,-18) -- (0,-4);
    \draw (0,5) -- (0,18);
    \draw[ggh double] (-24,0) -- (24,0);
    \draw[ggh cut] (-18,24) -- (18,-24);
    \draw (-36,18) -- (-24,18);
    \draw (-36,-18) -- (-24,-18);
    \draw (24,18) -- (36,18);
    \draw (24,-18) -- (36,-18);
    \node[anchor=east] at (-38,18) {$a$};
    \node[anchor=east] at (-38,-18) {$b$};
    \node[anchor=west] at (38,18) {$a$};
    \node[anchor=west] at (38,-18) {$b$};
  \end{tikzpicture}
  \caption{A top sector containing both $\mathcal F_7$ and $\mathcal F_8$
    as subsectors. The double line denotes the Higgs boson.}
  \label{fig:ggh-mixed-sector}
\end{figure}
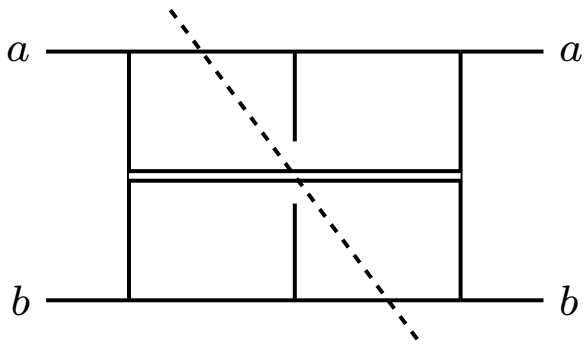
A natural way to seek stronger constraints is to consider positive integrals in
the common top sector shown in Fig.~\ref{fig:ggh-mixed-sector}, which contains
both masters $g_7=\mathcal{F}_7$ and $g_8=\mathcal{F}_8$.
In our positive-invariant conventions, a representative integral is
\begin{equation}
  \mathcal G(d)=\frac{1}{\Phi_4^S(d)}
  \int\frac{\dm \Phi_4^S}
  {s_{a1}\,s_{b2} \, s_{13} \, s_{23}\, (s_{a1}+s_{a3})\,(s_{b2}+s_{b3})}.
\end{equation}
Removing the last two denominators gives the integrand of $g_7$ and removing the
first two gives that of $g_8$.
The IBP reduction of this topology introduces no new master integrals. Every
integral in the family, including dotted and numerator integrals, reduces to
$g_1,g_2,g_7,g_8$:
\begin{equation}
  \label{eq:ggh-mixed-reduction}
  \mathcal G_{\boldsymbol a}(d)=C_{\boldsymbol a,1}(d)
  +C_{\boldsymbol a,2}(d)g_2(d)
  +C_{\boldsymbol a,7}(d)g_7(d)
  +C_{\boldsymbol a,8}(d)g_8(d).
\end{equation}
Here $\boldsymbol a$ specifies the propagator and numerator powers, and the
coefficients $C$ are rational functions of $d$. With the lower-sector integrals
fixed, different choices of powers give different inequalities for $g_7$ and
$g_8$. Even with these additional inequalities, the bounds improve slowly as the
dimension increases. We examine this slow convergence for the two integrals in
more detail below.

\begin{figure}[t]
  \centering
  \includegraphics[width=0.9\linewidth]{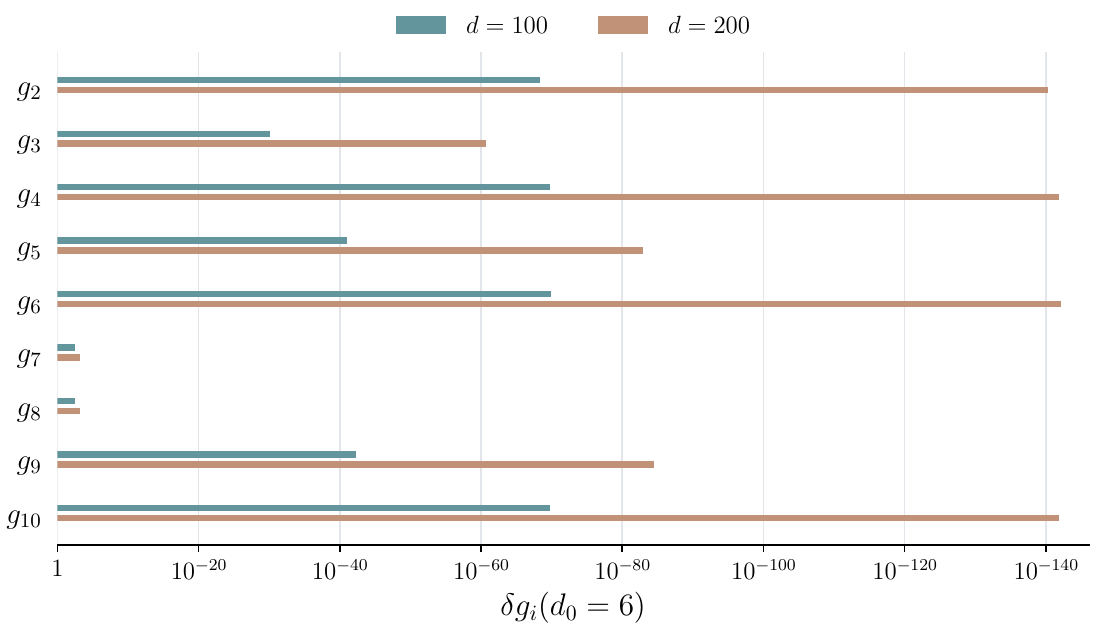}
  \caption{Interval widths $|\delta g_i(6)|$ for the soft master integrals
    $g_i$ at the reference dimension $d_0=6$. The two bars for each integral
    correspond to unit-width intervals at $d=100$ and $d=200$, propagated
    back through the DRR at leading order in $\ep$ with the lower-sector
    integrals held fixed.}
  \label{fig:ggh-drr-unit-change}
\end{figure}
With the lower-sector integrals fixed, we can use the DRR to propagate both
endpoints of an interval from a shifted dimension back to the reference
dimension. At fixed interval width in the shifted dimension, the precision of
the reference bounds increases with the amplification of the endpoint separation
under the forward DRR.
For either $g=g_7$ or $g=g_8$, the DRR reduce to a single equation
$g(d+2)=r(d)g(d)+b(d)$ with a known inhomogeneous term $b(d)$. In the range of
dimensions considered, $r(d)>0$, so positivity of the shifted master integral
gives a lower bound at the reference dimension. Positivity of an additional
integral whose IBP reduction has a negative coefficient of that master can
supply the upper bound once the other contributions are fixed or bounded.
The propagated upper and lower endpoints, $g_{\mathrm{u}}(d)$ and
$g_{\mathrm{l}}(d)$, satisfy the same DRR. Subtracting their equations gives a
recurrence for the interval width
$\delta g(d)=g_{\mathrm{u}}(d)-g_{\mathrm{l}}(d)$,
\begin{align}
  \label{eq:dgDRR}
  \left\{
  \begin{aligned}
    g_{\mathrm{u}}(d+2)&=r(d)g_{\mathrm{u}}(d)+b(d),\\
    g_{\mathrm{l}}(d+2)&=r(d)g_{\mathrm{l}}(d)+b(d)
  \end{aligned} \right. \quad
  \to
  \quad
  \delta g(d+2)&=r(d) \delta g(d),
\end{align}
The inhomogeneous term cancels, so the recurrence for $\delta g$ is
independent of the lower-sector integrals. An estimate of the width at
some large dimension $d_0+2(n-\ep)$ thus determines the corresponding
interval width at the reference dimension $d_0-2\ep$.
Writing $\delta g_n\equiv\delta g(d_0+2(n-\ep))$, the solution of
Eq.~\eqref{eq:dgDRR} is
\begin{equation}
  \label{eq:dg-hom-sol}
  \delta g_n=\left[\prod_{k=0}^{n-1}r(d_0+ 2(k-\ep))\right]\delta g_0
  =\frac{h(d_0+ 2(n-\ep))}{h(d_0-2\ep)}\,\delta g_0,
\end{equation}
where $h(d)$ satisfies the homogeneous recurrence $h(d+2)=r(d)h(d)$. At large
$n$, the asymptotic behaviour of $h(d)$ determines how a fixed width
$\delta g_n$ translates into the reference width $\delta g_0$.
Figure~\ref{fig:ggh-drr-unit-change} illustrates this effect at leading order in
$\ep$ for a unit interval width at the test dimension. For the same unit width
at the test dimension, the corresponding reference width changes only modestly
for $g_7$ and $g_8$ as the test dimension increases from $100$ to $200$. The
reference widths for the other soft masters decrease much more rapidly.
With the lower sectors fixed, the homogeneous solution for each master
$i=2,\ldots,10$ satisfies $h_i(\nu+1)=M_{ii}(\nu)h_i(\nu)$, where $\nu=d/2$ and
$M_{ii}(\nu)$ denotes the diagonal DRR entry evaluated at $d=2\nu$. Factoring
this entry as $M_{ii}(\nu)=\rho_i\prod_a(\nu-a)/\prod_b(\nu-b)$, with roots
counted with multiplicity, gives the solution directly in terms of Pochhammer
symbols
\begin{equation}
  \label{eq:ggh-homogeneous-mode}
  \frac{h_i(\nu+n)}{h_i(\nu)}
  =\rho_i^{\,n}\frac{\prod_a(\nu-a)_n}{\prod_b(\nu-b)_n}, \quad (a)_n = \frac{\Gamma(a+n)}{\Gamma(a)}.
 \end{equation}
The numerator and denominator have the same number of factors for each master.
For fixed $\nu$ and large $n$, the magnitude of the ratio in
Eq.~\eqref{eq:dg-hom-sol} therefore scales as $|\rho_i|^n n^{\alpha_i}$, where
$\alpha_i=\sum_b b-\sum_a a$. Table~\ref{tab:h-sol-asy} lists the large-$n$
parameters for all these integrals.
\begin{table}[!h]
  \centering
  \begin{tabularx}{0.8\linewidth}{|c| C C C C C C|}
    \hline
    $g_i$ & $g_2$ & $g_3$ & $g_4,g_6,g_{10}$ & $g_5$ & $g_7, g_8$ & $g_9$ \\ \hline\hline
    $\rho_i$ & -27 & -4 & -27 & 27/4 & 1 & 27/4 \\
    $\alpha_i$ & 1 & 3/2 & 2 & 3/2 & 2 & 5/2 \\ \hline
  \end{tabularx}
  \caption{Large-$n$ growth parameters of the homogeneous solutions for
    the soft master integrals.}
  \label{tab:h-sol-asy}
\end{table}
The short bars for $g_7$ and $g_8$ in Fig.~\ref{fig:ggh-drr-unit-change} reflect
their quadratic sensitivity to $n$. For the other masters shown, the sensitivity
grows exponentially with $n$.
The slow convergence for $g_7$ and $g_8$ is tied to the simple structure of
their common higher sector, which contains no independent master integrals. In
Eq.~\eqref{eq:ggh-mixed-reduction}, the rational IBP coefficients can change the
power of $d$ governing the response to variations in $g_7$ or $g_8$, but the
growth remains algebraic. In more complicated topologies, including those at
higher loop orders, higher sectors can contain irreducible master integrals that
couple to lower-sector masters with slowly converging bounds. These additional
masters can have faster-growing homogeneous solutions and provide further
opportunities to constrain the coupled system.

\subsection{Direct calculation from the large-\texorpdfstring{$d$}{d} expansion}
\label{sec:large-d-expansion}
As discussed in the preceding subsection, adding more complicated integrals from
the same and higher sectors to the set $\mathcal{C}$ of relations did not
improve the convergence for $g_7$ and $g_8$, owing to their relatively simple
structure. That same structure allows us to calculate these integrals directly
to high precision.
Expanding around the Gram maximum gives an asymptotic series in $1/d$. Its
leading term is fixed by the value of the weight made from propagators at the
maximum, and the higher coefficients follow by matching powers of $1/d$ in the
DRR. We truncate the expansion at the required order, re-expand it in $\ep$ at a
sufficiently large starting dimension, and use the DRR to evolve it back to the
dimension of interest.
The idea of using the large-$d$ asymptotic behaviour of Feynman integrals to fix
boundary conditions for dimensional recurrence relations was previously explored
in Refs.~\cite{Tarasov:1996br,Fleischer:2003rm}.
For $g_7$ and $g_8$, the first-order DRR system takes the form
\begin{alignat}{5}
  \label{eq:ggh-asymptotic-system}
  g_2(d+2)&=q_2(d) +M_{22}(d) &&g_2(d) && && &,\notag\\
  g_7(d+2)&=q_7(d)        &&        && +M_{77}(d)  g_7(d)&& &,\notag\\
  g_8(d+2)&=q_8(d) +M_{82}(d) &&g_2(d) && && +M_{88}(d)g_8(d)&.
\end{alignat}
Here $q_i(d)=M_{i1}(d)$, since $g_1=1$. In the normalization used here,
$\lim_{d\to\infty}g_i(d)=w_i(s^*)$, where $s^*$ is the configuration that
maximizes $\Delta_S$. At this point, $s_{ai}^*=s_{bi}^*=1/6$ and $s_{ij}^*=1/18$
for $i\ne j$. Evaluating the denominator factors at these values, with the
momentum labels of Fig.~\ref{fig:ggh-mixed-sector}, gives
\begin{table}[t]
  \centering
  \begin{tabularx}{0.6\linewidth}{c X X X}
    $d_{0,\max}$ & $K$ & $\Delta g_7(6)$  & $\Delta g_8(6)$  \\ \hline
    100 & 20  & $10^{-31}$  & $10^{-31}$ \\
    100 & 40  & $10^{-55}$  & $10^{-56}$ \\
    200 & 40  & $10^{-68}$  & $10^{-69}$ \\
    200 & 80  & $10^{-109}$ & $10^{-103}$ \\
    400 & 80  & $10^{-134}$ & $10^{-128}$ \\
    400 & 100 & $10^{-156}$ & $10^{-148}$ \\ \hline
  \end{tabularx}
  \caption{Relative discrepancies between the results of the large-dimension
    expansion followed by backward recurrence and the analytic values.
    The relative discrepancy is $\Delta g_i(6) = |g_i^{\mathrm{num}}(6)-g_i^{\mathrm{exact}}(6)|/|g_i^{\mathrm{exact}}(6)|$.    }
  \label{tab:ggh-large-d}
\end{table}
\begin{alignat}{3}
  \label{eq:dInf-c0-int278}
  w_2(s^*)&=\left.\frac{1}{(s_{a1}+s_{a3})s_{23}}\right|_{s=s^*}
    & & =3\cdot18 & & =54,\\
  w_7(s^*)&=\left.\frac{1}{s_{a1}s_{b2}s_{13}s_{23}}\right|_{s=s^*}
    && =6^2\cdot18^2 && =11664,\\
  w_8(s^*)&=\left.\frac{1}{(s_{a1}+s_{a3})(s_{b2}+s_{b3})s_{13}s_{23}}\right|_{s=s^*}
    && =3^2\cdot18^2 && =2916.
\end{alignat}
With the leading coefficients fixed, we insert the ansatz
\begin{equation}
  \label{eq:ggh-asymptotic-ansatz}
  g_i(d)\sim\sum_{n=0}^{\infty}\frac{a_{i,n}}{d^n},\qquad
  i=2,7,8,\qquad a_{2,0}= 54,\, a_{7,0} = 11664, \, a_{8,0} = 2916,
\end{equation}
into Eq.~\eqref{eq:ggh-asymptotic-system} and match equal powers of $1/d$. The
lower-sector coefficients of $g_2$ are determined first, followed by those of
$g_7$ and $g_8$. For this first-order system, the leading coefficient of each
series from Eq.~\eqref{eq:dInf-c0-int278} suffices to construct the $1/d$
expansion to the required order. The first few terms are
\begin{align}
  \label{eq:ggh-large-d-series}
  g_2(d)&=54+\frac{135}{d}+\frac{579}{d^2}
    +\frac{4905}{2d^3}+\mathcal O(d^{-4}),\notag\\
  g_7(d)&=11664+\frac{69984}{d}+\frac{448416}{d^2}
    +\frac{2663280}{d^3}+\mathcal O(d^{-4}),\notag\\
  g_8(d)&=2916+\frac{14580}{d}+\frac{86589}{d^2}
    +\frac{487377}{d^3}+\mathcal O(d^{-4}).
\end{align}

To demonstrate the method, we compute the leading coefficients of $g_7$ and
$g_8$ at order $\ep^0$. We truncate the $1/d$ series through order $d^{-K}$,
re-expand in $\ep$ at $d=d_{0,\max}-2\ep$ for a large even $d_{0,\max}$, and
apply the DRR backwards to reach $d=6-2\ep$.
Table~\ref{tab:ggh-large-d} shows the accuracy of the leading $\ep$-expansion
coefficients at $d_0=6$ for different truncation orders $K$ and starting
dimensions $d_{0,\max}$. We obtain the analytic reference values by shifting the
known expansions of Ref.~\cite{Anastasiou:2013soft} from $d=4-2\ep$ to
$d=6-2\ep$, giving
\begin{equation}
  \label{eq:ggh-large-d-references}
  g_7(6)=665280-55440\pi^2,\qquad
  g_8(6)=166320(10-\pi^2).
\end{equation}
For $d_{0,\max}=400$ and $K=100$, the leading coefficients are
\begin{align}
  \label{eq:ggh-large-d-value} g_7(6)&=\texttt{118109.1320036059581718158189668661810582}\ldots,\notag\\
  g_8(6)&=\texttt{21687.3960108178745154474569005985431746}\ldots,
\end{align}
The relative discrepancies from the analytic values are of order $10^{-150}$.

\section{Conclusion}
\label{sec:conclusion}
We have presented a numerical method for the evaluation of phase-space master
integrals based on positivity constraints and dimensional recurrence relations.
The method exploits the finiteness and positivity of phase-space integrals at
sufficiently large space-time dimensions. A suitable normalization extends the
positivity property to individual coefficients of the expansion in the
dimensional regulator.
Our examples demonstrate that the method achieves high precision for all
massless five-particle phase-space master integrals and for the more complicated
soft master integrals for Higgs production in gluon fusion. For two simpler
integrals in the latter case, convergence is considerably slower. We identify
the origin of this behaviour in the polynomial growth of the corresponding
homogeneous solutions of the dimensional recurrence relations and demonstrate
how the problem can be overcome by combining a large-(d) expansion with backward
dimensional recurrence.
The proposed method can, in principle, also be applied to loop integrals
admitting a positive integral representation. However, ultraviolet divergences
generally preclude a common region of convergence extending to arbitrarily large
$d$, making the application of the method more involved.
A particularly interesting direction for future applications is the extension of
the method to higher-order calculations involving several master integrals per
sector. In such cases, the direct solution of dimensional recurrence relations
is considerably more involved than in the single-master integral
case~\cite{Lee:2017ftw,Lee:2017yex}.
%

\acknowledgments
I would like to thank Franz Herzog for the fruitful discussions that gave rise
to the idea for this work. The work is supported by the ERC Consolidator Grant
101169614.
\bibliographystyle{JHEP}
\bibliography{ps-pos-drr}
\end{document}